\documentclass[ reprint,
superscriptaddress,
nobibnotes,
amsmath,amssymb,
aps,
prx,onecolumn
]{revtex4-2}

\usepackage[utf8]{inputenc}
\usepackage{amsmath}
\usepackage{amsfonts}
\usepackage{amssymb}
\usepackage{graphicx}
\usepackage{color}
\usepackage{txfonts}
\usepackage{float}
\usepackage[titletoc]{appendix}
\usepackage[colorlinks={true}]{hyperref}
\hypersetup{
    citecolor={blue},
    filecolor={blue},
    linkcolor={blue},
    urlcolor={black}
}

\usepackage{graphicx,epsfig,epstopdf}
\usepackage{amsmath} 
\usepackage{bm}
\usepackage{color}
\usepackage{subfig}
\usepackage{caption}
\usepackage{amssymb} 
\DeclareMathAlphabet{\mathcal}{OMS}{cmsy}{m}{n}
\newcommand{\be}{\begin{eqnarray}}
\newcommand{\bc}{\begin{center}}
\newcommand{\ec}{\end{center}}

\newcommand{\nn}{\nonumber}

\newcommand{\ex}[1]{\langle#1\rangle}

\newcommand{\ket}[1]{ |#1\rangle}
\newcommand{\bra}[1]{\langle #1|}

\usepackage{centernot}
\usepackage{cancel}

\begin{document}
\title{Classification strategies for spontaneous emission signals from nitrogen vacancy centers}

\author{Arunangshu Debnath}
\email{arunangshu@episteme99.com}
\affiliation{Episteme99 UG, Hamburg, Germany}

\begin{abstract}
A mechanistic understanding of vibrationally modulated electronic dynamics in nitrogen-vacancy centers is crucial for developing a microscopic driven-dissipative model of optically detected magnetic resonance, the phenomenon central to their quantum-sensing functionality. Spontaneous emission from nitrogen-vacancy centers comprises two separable components: fluorescence and spontaneous Raman scattering. In this article, we develop a theoretical framework based on a minimal microscopic model to identify and isolate these two contributions. Using a Liouville-space formalism, which provides a convenient basis for incorporating dissipative effects, we show that dephasing rates govern their relative spectral intensities. We discuss that these two classes of pathways can be controlled via pulse shaping. This framework establishes a foundation for future extensions incorporating nonradiative pathways and numerical simulations of optically detected magnetic resonance properties.
\end{abstract}

\maketitle
\date{\today}

\section{Introduction}\label{sec:intro}
The negatively charged nitrogen-vacancy ($\text{NV}^-$) defect in diamond, hereafter refereed as NV centers, have shown promises to be useful as deployable sensors capable of detecting small magnetic fields. Spontaneous emission from NV centers are crucial for the optically detected magnetic resonance that dictates the core functioning of the quantum sensor \cite{doherty2013nitrogen, segawa2023nanoscale, yu2021molecular, yoon2025quantum}.
The nitrogen-vacancy center consists of two electronic manifolds—the ground and excited triplet manifolds, denoted $^3A_2$ and $^3E$—each containing three magnetic sublevels. In the ground state, the $m_s = 0$ sublevel lies below the degenerate $m_s = \pm 1$ sublevels by a zero-field splitting of $D_{\mathrm{gs}} \approx 2.87~\text{GHz}$ ($\approx 11.9~\mu\text{eV}$); similarly, the excited-state zero-field splitting is $D_{\mathrm{es}} \approx 1.42~\text{GHz}$ ($\approx 5.9~\mu\text{eV}$). Electric-dipole-allowed, spin-conserving ($\Delta m_s = 0$) transitions between $^3A_2$ and $^3E$ occur at a zero-phonon line (ZPL) energy of $E_{\mathrm{ZPL}} = 1.945~\text{eV}$.
Spin-orbit coupling mediates nonradiative intersystem crossing (ISC) preferentially from the $^3E$ ($m_s = \pm 1$) sublevels into the singlet state $^1A_1$. Lattice phonons act as a source of dephasing, giving rise to both intra-manifold and nonradiative relaxation. \cite{doherty2013nitrogen, huxter2013vibrational, goldman2015phonon, su2019luminescence, alkauskas2014first, razinkovas2021vibrational, gali2011ab, liu2021spectral, zhang2026unraveling, debnath2026theoretical, debnath2013dynamics}.
Optical excitations between ground and excited electronic states in the presence of a magnetic field result in a competition between state-dependent radiative emission and nonradiative relaxation pathways. The nonradiative relaxation pathways lead to a drop in fluorescence; this physical mechanism is key to the functioning of a quantum sensor. \\
In nonrelativstic quantum field theories, the interaction with the vacuum modes of the external radiation field describes spontaneous emission processes. It may have two distinct components, namely fluorescence and Raman. In the spectroscopy of few-level emitters, Raman profiles are characterized by narrow spectral peaks that are shifted away from the excitation frequencies; they correspond to vibrational excitations with spectral linewidths set by dephasing. In comparison, fluorescence profiles are often broad, where Stokes-shifted spectral peaks reflects vibrational relaxation within the excited electronic states \cite{mukamel1995principles, Berne2000}.
Commonly, the optical techniques use electronically off-resonant excitation and the parametric dependence of spectral intensities on detuning parameters to distinguish between Raman scattering and fluorescence components. However, close to optical resonance, this distinction is often blurred. This is especially relevant when vibrational modes dynamically modulate the electronic transitions, leading to the coexistence of narrow Raman lines and a broad emission background \cite{mukamel1995principles, Placzek1962, Champion2010, Berne2000}.\\
In this article, we focus on the electronic excitation dynamics in presence of vibrational relaxation and develop a theory for the electronic-state dynamics of the NV center which allows calculations of spontaneous emission signals accounting for both fluorescence and spontaneous Raman components. We show that spontaneous Raman pathways cannot be accommodated within a rate-equation model and can become significant for off-resonant excitations and for certain choices of excited-state dephasing parameters. Since the coherence components can be optically modulated and determines the steady state populations, it can open up new operational regime for optically detected magnetic resonances.\\
Next, in Sec.~\ref{sec:theory}, we develop a perturbative diagrammatic theory of spontaneous emission, derive the measurable signals in terms of computable sum-over-states expressions, and discuss the limits in which the distinction between the two components is important. Subsequently, in Sec.~\ref{sec:conclusion}, we discuss the relevance of the derived signal components to the NV center and elaborate on future theoretical developments necessary for ODMR simulations.
\section{Theory}\label{sec:theory}
We begin by considering the two electronic states of the NV center, denoted $\ket{g}$ and $\ket{e}$, with the fundamental electronic excitation energy defined as $\omega_{eg}^0$. We also include two vibrational levels per electronic state, denoted $\ket{a} = \ket{g,0}$, $\ket{c} = \ket{g,1}$, $\ket{b} = \ket{e,0}$, and $\ket{d} = \ket{e,1}$. 
The nuclear Hamiltonians associated with the ground and excited electronic manifolds satisfy
\begin{align}H_g \ket{i} &= E_i \ket{i} \quad (i = a, c), (H_e + \omega_{eg}) \ket{j} &= E_j \ket{j} \quad (j = b, d),\end{align}
where $a$ and $c$ label vibrational levels of $\ket{g}$, and $b$ and $d$ label vibrational levels of $\ket{e}$. The total system Hamiltonian is given by
\begin{equation}H = \ket{g} H_g \bra{g} + \ket{e} \left[ H_e + \omega_{eg} + \delta\omega_{eg}(t) \right] \bra{e},\end{equation}
where interactions with the phonon bath induce a stochastic modulation $\delta\omega_{eg}(t)$ of the electronic energy gap. The time evolution of the density matrix $\rho$ obeys the Liouville equation
\begin{equation}\frac{d\rho}{dt} = -iL\rho - \Gamma\rho,\end{equation}
where the Liouville superoperator is defined as $L\rho \equiv [H, \rho]$ and $\Gamma$ describes phenomenological vibrational relaxation. The NV center is driven by a laser field with complex envelope $\mathcal{E}(t)$ and carrier frequency $\omega_1$, which couples to the transition at frequency $\omega_{ad}$. Subsequent vibrational relaxation within the excited electronic manifold leads to emission at frequencies $\omega_{bc}$ shifted away from the excitation frequency.\\
The emitter Hamiltonian $H_0 = \sum_j E_j \ket{j}\bra{j}$ governs free evolution of the electronic-vibrational dynamics.
In the rotating-wave approximation (RWA), the dipolar interaction with a continuous-wave monochromatic excitation field $\mathcal{E}_1$ of carrier frequency $\omega_1$ is governed by: $H_{\mathrm{int}} = \mathcal{E}_1 V^\dagger e^{-i\omega_1 t} + \mathcal{E}_1^* V e^{i\omega_1 t}$,
where $V^\dagger = \sum_{\alpha \in {b,d}} \sum_{\beta \in {a,c}} \mu_{\alpha\beta} \ket{\alpha}\bra{\beta}$ promotes transitions from $^3A_2$ to $^3E$, weighted by the respective Franck–Condon overlap factors.The reduced density matrix of the vibronic system $\rho(t)$ obeys the Liouville–von Neumann equation. To evaluate its perturbative dynamics, we define the left- and right-acting superoperators $V_L O = V O$ and $V_R O = O V$, as well as the commutator and anticommutator superoperators $V_- O = [V, O]$ and $V_+ O = \{V, O\}$. \cite{Dorfman2012, Rahav2010, debnath2026photon, debnath2023theory}.\\
To formulate the frequency-domain spontaneous light emission (SLE) signal from a driven quantum system, the derivation begins with the nonequilibrium expectation value of the dipole superoperators in the rotating-wave approximation. 
\begin{equation}
S(\omega_2, \omega_1) = \int d\tau , \exp(-i\omega_2 \tau) \langle \mathcal{T} V_L(t - \tau) V_R^\dagger(t) \rangle_D,
\end{equation}
where $\langle \mathcal{T} V_L(t - \tau) V_R^\dagger(t) \rangle_D$ denotes the expectation value with respect to the nonequilibrium density matrix of the driven system. Writing the propagators explicitly, we obtain

\begin{align}
& \langle \mathcal{T} V_L(t-\tau) V_R^\dagger(t) \rangle_D = \ex{ \mathcal{T} V_L(t-\tau) V_R^\dagger(t) \nn\\
&\quad \times \exp\biggl[ -i \int d\tau_1 , \mathcal{E}(\tau_1) V_-^\dagger(\tau_1) e^{-i\omega_1 \tau_1} \nn\\
&\quad - i \int d\tau_2 , \mathcal{E}^*(\tau_2) V_-(\tau_2) e^{i\omega_1 \tau_2} \biggr] }.
\end{align}
The detection mode is initially in the vacuum state. The spontaneous emission (or single-photon counting) signal requires two matter-field interactions with the driving-field mode and two with the detection mode. The corresponding Schwinger–Keldysh loop therefore contains four vertices: two absorptions and two emissions distributed across the two branches representing the bra and ket of the density operator. 
\begin{figure}[ht!]
 \includegraphics[width=.48\textwidth]{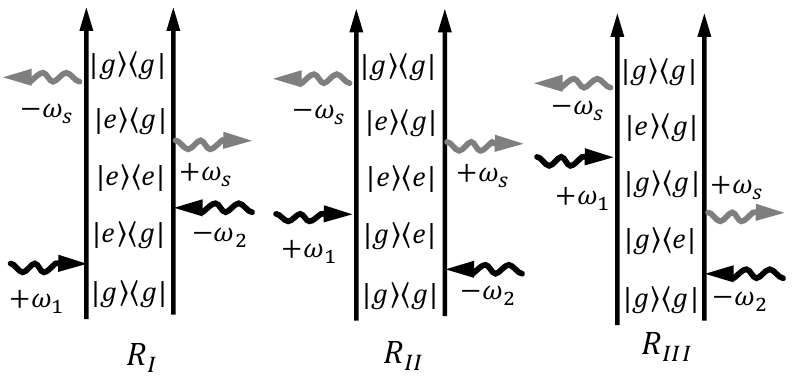}
 \caption{Liouville-space diagrams representing the three pathways that contribute to the spontaneous emission signal. Black lines denote interactions with the driving-field modes, and gray lines denote interactions with the vacuum-field modes responsible for spontaneous emission into free space. The first two diagrams contribute exclusively to the fluorescence signal, whereas the last diagram contributes to both fluorescence and spontaneous Raman signals. In the first two diagrams, density-operator population terms are generated, in contrast to the last diagram, where only density-operator coherence terms are present.}
  \label{fig:feyndiag}
\end{figure}
Expanding the driven density matrix to second order in the incident optical field $\mathcal{E}(t)$ yields the perturbative correlation functions governing the emission of a photon at frequency $\omega_2$:
\begin{align}
    S_{\text{SLE}}(t) &= \frac{4\pi}{\Omega} \omega_2 \operatorname{Re} \int_{-\infty}^t d\tau \int d\tau_1 \int d\tau_2 \exp(i\omega_2(t-\tau)) \nn\\&
    \langle \mathcal{T} V_L(t) V_R^\dagger(\tau) V_L^\dagger(\tau_2) V_R(\tau_1) \rangle \langle \mathcal{T} \mathcal{E}_L(r, \tau_2) \mathcal{E}_R^\dagger(r, \tau_1) \rangle
\end{align}
which leads to
    \begin{align}
    & S_I(\omega_2, \omega_1, t) = \int_0^\infty d\tau \exp(-i\omega_2\tau) \int_{-\infty}^{t-\tau} d\tau_1 \int_{-\infty}^{\tau_1} d\tau_2 \nn\\&
    \exp(-i\omega_1(\tau_1 - \tau_2)) \langle V_R^\dagger(t) V_L(t-\tau) V_L^\dagger(\tau_1) V_R(\tau_2) \rangle \mathcal{E}_1(\tau_1) \mathcal{E}_1^*(\tau_2) \nn\\
    & S_{II}(\omega_2, \omega_1, t) = \int_0^\infty d\tau \exp(-i\omega_2\tau) \int_{-\infty}^{t-\tau} d\tau_2 \int_{-\infty}^{\tau_2} d\tau_1 \nn\\&
    \exp(-i\omega_1(\tau_1 - \tau_2)) \langle V_R^\dagger(t) V_L(t-\tau) V_R(\tau_2) V_L^\dagger(\tau_1) \rangle \mathcal{E}_1(\tau_1) \mathcal{E}_1^*(\tau_2)  \nn\\
    & S_{III}(\omega_2, \omega_1, t) = \int_{-\infty}^t d\tau_2 \exp(-i\omega_2\tau) \int_{t-\tau_2}^\infty d\tau \int_{-\infty}^{t-\tau} d\tau_1  \nn\\&
    \exp(-i\omega_1(\tau_1 - \tau_2)) \langle V_R^\dagger(t) V_R(\tau_2) V_L(t-\tau) V_L^\dagger(\tau_1) \rangle \mathcal{E}_1(\tau_1) \mathcal{E}_1^*(\tau_2)
\end{align}
The expression is valid for general driving fields. For classical laser pulses, the two-point correlation function of the incoming fields factorizes into products of individual field amplitudes, reducing to the product of the driving laser field profiles \cite{debnath2026coherent, Mukamel2011, Mukamel1997, mukamel1995principles}. The signal, however, depends on the four-point dipole correlation function, which accounts for distinct combinations of excitation and deexcitation processes. In Fig.~\ref{fig:feyndiag} pathways $R_{\mathrm{I}}$ and $R_{\mathrm{II}}$, the diagrams generate density-operator populations between the excitation and emission processes; they denote processes contributing to fluorescence. In pathway $R_{\mathrm{III}}$, the diagrams generate density-operator coherences only; they contribute to both Raman and fluorescence processes.\\
For CW driving, the frequency domain signal is obtained as
\begin{align}
    S_{\text{SLE}}(\omega_2, \omega_1) &= -2 \text{Im}[ R_I(\omega_2, 0, \omega_1) + R_{II}(\omega_2, 0, -\omega_1) \nn\\&
    + R_{III}(\omega_2, \omega_2 - \omega_1, -\omega_1)  ] 
\end{align}
where
\begin{align}
    R_I(\omega_2, 0, \omega_1) &= \langle V_L \mathcal{G}(\omega_2) V_R \mathcal{G}(0) V_R \mathcal{G}(\omega_1) V_L \rangle \nn\\ 
    R_{II}(\omega_2, 0, -\omega_1) &= \langle V_L \mathcal{G}(\omega_2) V_R \mathcal{G}(0) V_L \mathcal{G}(-\omega_1) V_R \rangle \nn\\ 
    R_{III}(\omega_2, \omega_2 - \omega_1, -\omega_1) &= \langle V_L \mathcal{G}(\omega_2) V_L \mathcal{G}(\omega_2 - \omega_1) V_R \mathcal{G}(-\omega_1) V_R \rangle
\end{align}
These diagrams describe three pathways contributing to the signal. Expanding the formal expressions in the basis of vibronic eigenstates of the NV center yields a sum-over-states expression given by
\begin{align} S_{\text{SLE}}(\omega_L, \omega_s) &= 2\operatorname{Im} \sum_{a,b,c,d} P(a) V_{ab} V_{bc} V_{cd} V_{da} \nn\\&
\Big[ \langle \mathcal{G}_{cb}(-\omega_s) \mathcal{G}_{db}(0) \mathcal{G}_{ab}(-\omega_L) \rho_g \rangle \nn\\ & 
+ \langle \mathcal{G}_{dc}(\omega_s) \mathcal{G}_{db}(0) \mathcal{G}_{ab}(-\omega_L) \rho_g \rangle \nn\\ & 
+ \langle \mathcal{G}_{dc}(\omega_s) \mathcal{G}_{ac}(\omega_s - \omega_L) \mathcal{G}_{ab}(-\omega_L) \rho_g \rangle \Big] 
\end{align} 
Finally, writing the frequency domain Green's functions explicitly we obtain
%
    \begin{align}
     & S_I(\omega_s, \omega_L) = -i \sum_{a,b,c,d} P(a) V_{ad} V_{dc} V_{cb} V_{ba} \nn\\&
     \left[ \frac{1}{(\omega_2 - \omega_{bc} + i\Gamma_{bc})(-\omega_{bd} + i\Gamma_{bd})(\omega_1 - \omega_{ba} + i\Gamma_{ba})} \right] \nn\\
    & S_{II}(\omega_s, \omega_L) = -i \sum_{a,b,c,d} P(a) V_{ad} V_{dc} V_{cb} V_{ba} \nn\\&
    \left[ \frac{1}{(-\omega_2 - \omega_{cd} + i\Gamma_{cd})(-\omega_{bd} + i\Gamma_{bd})(\omega_1 - \omega_{ba} + i\Gamma_{ba})} \right] \nn\\
    & S_{III}(\omega_s, \omega_L) = -i \sum_{a,b,c,d} P(a) V_{ad} V_{dc} V_{cb} V_{ba} \nn\\&
    \left[ \frac{1}{(\omega_1 - \omega_2 - \omega_{ca} + i\Gamma_{ca})(-\omega_2 - \omega_{cd} + i\Gamma_{cd})(\omega_1 - \omega_{ba} + i\Gamma_{ba})} \right]
\end{align}
where $P(a)$ is the ground-state population, $\omega_{ba}=\omega_b-\omega_a$, and $\gamma_{ba}$ is the dephasing rate. \\
The total spontaneous light emission signal can be separated into a coherent Raman scattering term ($S_{\text{RAMAN}}$) and an incoherent, sequential fluorescence term ($S_{\text{FL}}$) 
\begin{align}
     S_{\text{SLE}}(\omega_1, \omega_2) = S_{\text{RAMAN}}(\omega_1, \omega_2) + S_{\text{FL}}(\omega_1, \omega_2) 
 \end{align}
using the mathematical identity: $(\omega_2 - \omega_1 + \omega_{ca} + i\Gamma_{ca})^{-1} = \text{P}(\omega_2 - \omega_1 + \omega_{ca})^{-1} - i\pi\delta(\omega_2 - \omega_1 + \omega_{ca})$, in the limit $\Gamma_{ca} \to 0$ to the third pathway, following which,
the coherent Raman component yields
\begin{align}
    S_{\text{RAMAN}}(\omega_1, \omega_2) &= 2\pi \sum_{a,c} P(a) \vert{}\sum_{b} \frac{\mu_{cb}\mu_{ba}}{\omega_{ba} - \omega_L + i\Gamma} \vert{}^2 \nn\\&
    \delta(\omega_{ca} + \omega_s - \omega_L)
\end{align}
and the sequential fluorescence component yields
\begin{align}
    S_{\text{FL}}(\omega_1, \omega_2) &= \sum_{a,c} \sum_{b,d}  P(a) \mu_{ab}\mu_{bc}\mu_{cd}\mu_{da} \nn\\ & 
    \times \frac{2\hat{\Gamma}}{\omega_{bd} + i\gamma} \frac{1}{\omega_{ba} - \omega_L + i\Gamma} \frac{1}{\omega_{da} - \omega_L - i\Gamma} \nn\\ & 
    \times \left[ \frac{1}{\omega_{dc} - \omega_s - i\Gamma} - \frac{1}{\omega_{bc} - \omega_s + i\Gamma} \right]
\end{align}
Mathematically, the separation arose from the decomposition of the principal-value part and led to the identification of separate coherent Raman and incoherent fluorescence contributions. The pure-dephasing rate associated with the excited-state propagator appeared as a parameter that governs their relative contributions.  
In diamond, coupling of the NV-center orbital states to lattice acoustic phonons induces elastic pure dephasing at rate $\hat{\Gamma}$, broadening the optical coherence dephasing rate to $\Gamma = \hat{\Gamma} + \frac{1}{2}\gamma$, where $\gamma$ is the radiative decay rate of the $^3E$ manifold. 
In the cryogenic limit, dynamic Jahn–Teller effects and acoustic-phonon dephasing are suppressed such that $\hat{\Gamma} \to 0$. Under this condition, the principal-value contribution of pathway $\mathrm{III}$ destructively interferes with pathways $\mathrm{I}$ and $\mathrm{II}$, driving $S_{\mathrm{FL}} \to 0$. As temperature increases, the growth of $\hat{\Gamma}$ redistributes oscillator strength from narrow Raman lines into the broad ZPL and phonon-sideband fluorescence.
Within the Markovian description of vibrational relaxation, the ratio of fluorescence to Raman emission remains independent of the laser detuning $\omega_1 - \omega_{ba}$. Under realistic conditions, this behavior requires further investigation, as phonon-bath fluctuations with a finite correlation time $\tau_c$ may render $\hat{\Gamma}(\omega_1 - \omega_{ba})$ frequency-dependent.
\section{Conclusion}\label{sec:conclusion}
In this article, we developed a Liouville-space description of the spontaneous emission process in NV centers. The spontaneous emission signals were evaluated to lowest order in perturbation theory with respect to the incoming field. While the emitted SLE intensity scales linearly with the weak incident-field intensity, the underlying process is governed by a four-point correlation function of the transition dipole operator. The coherent four-wave mixing techniques, which also depend on four-point correlation functions involve only classical fields. Then SLE couples a single classical incoming laser mode ($\omega_1$) and to a spontaneously emitted radiation mode ($\omega_2$) that is initially in the vacuum state $\ket{0}$ and acquires population upon photodetection.
We used phenomenological relaxation rates via a reduced density-matrix description to incorporate the effect of the phonon bath. The diagrams in Fig.~\ref{fig:feyndiag} describes the processes. Pathways $I$ and $II$ propagate through excited-state populations ($\rho_{bd}$ or $\rho_{bb}$) and contribute exclusively to sequential fluorescence. Pathway $III$ propagates through ground-state vibronic coherences ($\rho_{ac}$) prior to emission and contributes to both fluorescence and Raman scattering.\\
It is known that the spontaneous Raman scattering process characterized by narrow linewidths (typically $< \text{a few cm}^{-1}$) centered at $\omega_1 - \omega_2 = \omega_{ca}$, which shift linearly as the excitation frequency $\omega_1$ is tuned. In contrast, fluorescence is a sequential absorption-emission process characterized by broad spectral bands around the electronic transition $\omega_2 \approx \omega_{bc}$.
Within the model, decomposing the principal-value term via a mathematical identity separated the Raman resonance ($S_{\mathrm{RAMAN}}$) within pathway $\mathrm{III}$ from the remaining terms, which combined with pathways $\mathrm{I}$ and $\mathrm{II}$ to yield the fluorescence spectrum ($S_{\mathrm{FL}}$).
Coupling the NV center to a phonon bath introduces a pure-dephasing rate $\hat{\Gamma}$, which serves two distinct physical roles: it broadens the homogeneous electronic linewidth $\Gamma = \hat{\Gamma} + \frac{1}{2}\gamma$ (where $\gamma$ is the inverse excited-state lifetime), and it disrupts the destructive interference between Liouville pathways, redistributing emission intensity from the coherent Raman channel into the incoherent fluorescence channel. Realistic non-Markovian baths possess finite correlation timescales which can be, modeled via an overdamped Brownian oscillator.
The Liouville-space description adopted in this article offers several advantages. In particular, it provides a rigorous pathway decomposition that distinguishes between excited-state population elements $\rho_{bb}$ and vibronic coherences $\rho_{ab}$ and $\rho_{ac}$, which contribute differently to the spontaneous emission signal~\cite{debnath2022entangled, debnath2020entangled}.
In passing, we note that fluorescence signals are incoherent and therefore do not carry phase information. Using multiple pulses with well-defined relative phases enables the recovery of pathway information. This class of techniques, known as phase cycling, has been demonstrated in both the NMR and optical domains. For single emitters, phase cycling retrieves information equivalent to heterodyne-detected multidimensional spectra while maintaining background-free sensitivity~\cite{Rezus2012, Lettow2010}. Such protocols may prove beneficial for both sensing and computing using NV centers as a platform, as well as for integrated photonics with novel photon sources~\cite{chen2020optimisation, fuchs2008excited, barry2020sensitivity}. 

\begin{acknowledgments}
A.D. acknowledges funding from IFB (Hamburgische Investitions- und Förderbank), Hamburg, and infrastructure facilities made available via Start-up Labs Bahrenfeld, Hamburg, Germany.\end{acknowledgments}

\bibliography{apssamp}
\end{document}